\documentclass[prx,twocolumn,aps,amsmath,amssymb]{revtex4}
\usepackage[T1]{fontenc}
\usepackage[utf8]{inputenc}
\usepackage{fancyhdr}
\usepackage{graphicx}
\usepackage{amsmath}
\usepackage{amssymb}
\usepackage{dcolumn}
\usepackage{float}
\usepackage{bm}
\usepackage{multirow}
\usepackage{booktabs}
\usepackage{amsfonts,times}
\usepackage{parskip}
\usepackage[breaklinks=true,colorlinks,citecolor=blue,linkcolor=blue,urlcolor=blue]{hyperref}

\renewcommand{\Re}{\mathrm{Re}\,}

\renewcommand{\Re}{\mathrm{Re}\,}

\DeclareMathAlphabet{\bi}{OML}{cmm}{b}{it}
\def\be{\begin{equation}}
\def\ee{\end{equation}}
\def\bearr{\begin{eqnarray}}
\def\eearr{\end{eqnarray}}

\begin{document}

\title{Optical response of a periodically driven $\alpha$-$T_3$ quantum ring}

\author{Koushik Chakraborty$^1$}
\thanks{These authors contributed equally.}
\author{Mijanur Islam$^2$}
\thanks{These authors contributed equally.}
\author{Lakpa Tamang$^1$}
\author{Tutul Biswas$^1$}
\email{tbiswas@nbu.ac.in}
\normalsize
\affiliation
{$^1$Department of Physics, University of North Bengal, Raja Rammohunpur-734013, India.\\
$^2$Department of Physics, University of Ottawa, Ottawa, K1N6N5, Canada.}
\date{\today}
\begin{abstract}
In this work, we consider a narrow quantum ring constructed from the $\alpha$-$T_3$ lattice, driven by off-resonant, high-frequency circularly polarized electromagnetic radiation. Employing the Floquet-Magnus expansion, we derive the quasienergy spectrum of the irradiated ring, showing that the radiation significantly alters its electronic properties. Notably, the irradiation renormalizes the unperturbed ring Hamiltonian and induces a valley dependent mass term into the spectrum. Some of the zero-field degeneracies of the spectrum are lifted by the irradiation. To characterize such modifications in the quasienergy spectrum, we further investigate the optical response of the system to a linearly polarized probe field of relatively low frequency.

\end{abstract}
\maketitle
\section{Introduction}
The fabrication of non-simply connected quantum structures such as quantum rings (QRs) paved the way to exploring some fascinating physical phenomena including Aharonov-Bohm (AB) effect \cite{AB_Eff1,AB_Eff2,AB_Eff3,AB_Eff4,AB_Eff5}, persistent currents \cite{Per_Curr1,Per_Curr2,Per_Curr3,Per_Curr4}, Kondo effect \cite{Kondo_Ring1,Kondo_Ring2,Kondo_Ring3} etc. Over the years QRs have been engineered on the surfaces of semiconductor heterostructure by various advanced techniques like  electric field induced depletion of two-dimensional electron gas \cite{AB_Eff4, AB_Eff5}, transforming self-assembled quantum dots realized on a GaAs surface into "atoll"-like structures \cite{Ring_atoll}, and atom manipulation \cite{Ring_atom}. The consideration of spin-orbit interaction in QRs \cite{Meijer} based on III-V semiconductor heterostructures has far reaching consequences, namely, a possible observation of spin Berry phase \cite{Ring_Berry}, applicabilty of QRs as spintronic quantum gates \cite{Ring_Gate1} and Aharonov-Casher devices \cite{Ring_AC}.

Apart from the conventional semiconductor QRs, there has been remarkable developments on graphene based QR systems over the past decades \cite{ref29,ref30,ref33,ref34,ref35,ref36}, from the perspectives of fundamental physics and possible technological applications. It is demonstrated how the valley degeneracy of graphene can be broken in a graphene quantum ring (GQR) by controlling the magnetic flux \cite{GQR_AB1}. The AB conductance oscillations in GQRs have been observed experimentally \cite{GQR_AB_Expt1, GQR_AB_Expt2}. Moreover, a number of theoretical studies \cite{ref33, GQR_AB_Th1, GQR_AB_Th2, GQR_AB_Th3, GQR_AB_Th4} have investigated the AB effect in various GQR systems (see Ref. \cite{GQR_AB_Review} for a review). GQRs also have offered a platform to study the effective time reversal symmetry (TRS) breaking \cite{GQR_TR}, persistent currents \cite{ref30, ref34, GQR_pers3, ref36}, electron-electron interaction \cite{GQR_Coulomb}, edge effects \cite{ref29, GQR_Edge1}, Klein tunneling \cite{GQR_Klein1, GQR_Klein2}, strain-induced pseudomagnetic fields \cite{GQR_strain}, zero-energy states \cite{GQR_ZeroEn1, GQR_ZeroEn2}, magnetic properties \cite{GQR_magnetic}, wavepacket revivals \cite{GQR_revival}, etc. A significant amount of works have been devoted to explore different aspects of bilayer and twisted-bilayer GQRs \cite{GQR_AB_Th1, GQR_revival, GQR_Electro_con, GQR_bilayer, GQR_TBG}. 

In recent years, quantum systems with enlarged pseudospin degrees of freedom ($S>1/2$) have attracted considerable attention due to their rich underlying physics. A prominent example is the $\alpha$-$T_3$ lattice \cite{Mag_Suscp,  THESIS}, which provides a continuous interpolation between graphene ($S=1/2$) and the dice lattice ($S=1$) \cite{dice1, dice2, dice3} by tuning the parameter $\alpha$ from 0 to 1. Over the past decade, this model has been extensively investigated theoretically in various physical contexts such as quantum Hall quantization \cite{T3_Hall1, T3_Hall2, e-ph1,e-ph2}, magneto-optical effects \cite{Mag_Opt1, Mag_Opt2, Mag_Opt3, Mag_Opt4}, Weiss oscillations \cite{Weiss}, Klein tunneling \cite{Klein2}, Andreev reflection \cite{Zhou2021, Kapri2023}, zitterbewegung \cite{ZB}, minimal conductivity \cite{Min_Con}, plasmons \cite{Plasmon}, topological phenomena \cite{Dice_Real_topo, Flo2, Topo_dice2, Spin_Hall_Phase, Flo5, Orbit_M}, etc. A QR based on the $\alpha$-$T_3$ lattice, hereafter referred to as an $\alpha$-$T_3$ QR or simply $\alpha$-QR, offers a unified platform to study the evolution of QR properties from the graphene limit ($\alpha=0$) to the dice-lattice limit ($\alpha=1$). By continuously tuning $\alpha$, one can systematically explore how the underlying lattice structure influences the properties of the quantum ring within a single theoretical framework. In a series of recent works, Islam et al. \cite{Islam2023,Islam_spin2024,Islam_screw2024,Islam_2025} have investigated the effects of an external magnetic field on the electronic properties of QRs based on the $\alpha$-$T_3$ lattice.

Floquet engineering offers a versatile approach to controlling the electronic and topological properties of quantum materials through time-periodic external driving \cite{Goldman}. In the high-frequency regime \cite{Eckardt}, the Floquet-Magnus expansion allows the periodically driven system to be described by an effective static Hamiltonian, with its parameters tunable through the amplitude and frequency of the applied field. In particular, off-resonant circularly polarized light can modify the band structure by breaking TRS and opening a topological gap \cite{Oka2009, Kitagawa2011}, thereby driving the system into nontrivial phases such as Chern-insulating states. Floquet engineering has been extensively explored in a variety of quantum materials, including $\alpha$-$T_3$ systems \cite{Tamang2021, Cheng2022, Iurov2024}. Under off-resonant circularly polarized irradiation, an $\alpha$-$T_3$ system can undergo a topological phase transition at $\alpha=1/\sqrt{2}$, characterized by a change in the Chern number from $C=1$ to $C=2$ \cite{Flo2}, which is also reflected in the corresponding behavior of the orbital magnetization \cite{Flo5}. More recently, Ref. \cite{Lee2025} theoretically investigated Floquet-induced topological phase transitions in a quantum spin Hall $\alpha$-$T_3$ system, revealing a rich variety of light-induced quantum phases that can be accessed by tuning the driving and system parameters. 

Although Floquet engineering has been extensively explored in unbounded or spatially extended quantum systems, comparatively less attention has been devoted to spatially confined quantum systems, particularly QRs, where the interplay between periodic driving and geometric confinement can significantly modify the quasienergy spectrum, thereby giving rise to distinct physical phenomena. A recent study demonstrated that linearly polarized, off-resonant, high-frequency electromagnetic radiation can substantially modify the electronic properties of Rashba spin-orbit coupled QRs \cite{Kozin2018}. In particular, the structure of the quasienergy levels and the spin polarization of the electrons were found to depend strongly on the characteristics of the applied radiation. Furthermore, the irradiation can alter both the electron effective mass and the strength of the spin-orbit coupling. However, similar studies even on irradiated GQRs are, to the best of our knowledge, still lacking. This motivates one to explore the effects of periodic electromagnetic irradiation on the electronic properties of $\alpha$-$T_3$ QRs, thus providing a unified framework for investigating Floquet engineering across QRs ranging from the graphene to the dice-lattice limits.

In this work, we theoretically investigate the optical response of an $\alpha$-QR irradiated by off-resonant circularly polarized light. Using the Floquet theory, we derive the effective Hamiltonian and obtain analytical expressions for the quasienergy spectrum and eigenstates. The longitudinal optical conductivity is then evaluated within the linear-response Kubo formalism by treating the circularly polarized field as the pump and a weak linearly polarized field as the probe. By comparing the graphene ($\alpha=0$), intermediate ($0<\alpha<1$), and dice ($\alpha=1$) regimes, with and without irradiation, we elucidate the origins of the optical resonances, establish the associated angular-momentum selection rules, and demonstrate how Floquet dressing reshapes the valley dependent optical response.

The remainder of this paper is organized as follows. Section \ref{sec:spectra} introduces the theoretical model and derives the effective Floquet Hamiltonian for the irradiated $\alpha$-QR. Section \ref{sec:long_cond} develops the linear response formalism and derives the longitudinal optical conductivity together with the optical selection rules. Sec. \ref{sec:results} presents the numerical results and discusses the effects of the lattice parameter $\alpha$ and circularly polarized light on the quasienergy spectrum and optical conductivity. Finally, Sec. \ref{sec:conc} summarizes the principal conclusions.

\section{Quasienergy Spectrum of An irradiated $\alpha$-QR}
\label{sec:spectra}
\begin{figure}
\centering
\includegraphics[width=8 cm, height=7 cm]{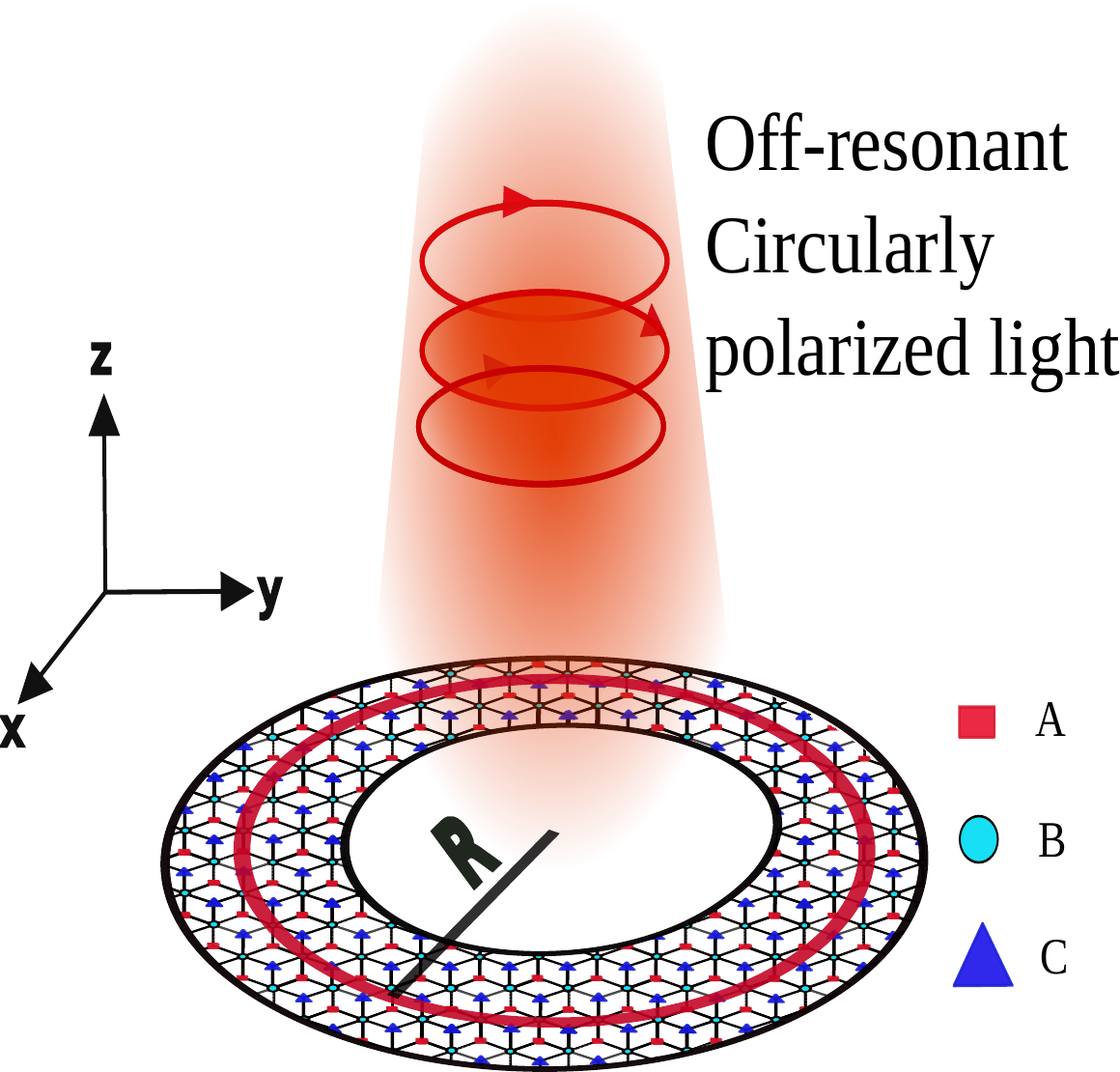}
\caption{A schematic diagram of an 
$\alpha$-QR of radius $R$, driven by an off-resonant circularly polarized time-periodic radiation. Here, the finite width of the ring is shown for the sake of a better visualization.}
\label{fig:schematic}
\end{figure}

We consider a narrow quantum ring of radius $R$ fabricated from an $\alpha$-$T_3$ lattice, which is subjected to an off-resonant circularly polarized light falling normally on the plane of the ring, as illustrated schematically in Fig. \ref{fig:schematic}. The $\alpha$-$T_3$ lattice is a two-dimensional tripartite system comprising three inequivalent sublattices, $A$, $B$, and $C$, within each unit cell. The $C$ site is located at the center of each hexagon formed by the $A$ and $B$ sites, is coupled exclusively to the $B$ sublattice with hopping amplitude $\alpha t$, while the $A$–$B$ coupling has amplitude $t$. The parameter $\alpha \in [0,1]$ continuously interpolates between graphene ($\alpha=0$) and the dice lattice ($\alpha=1$). Near the two inequivalent valleys, namely $K$ and $K^\prime$,  the low-energy excitation of quasiparticles is governed by an  $\alpha$-dependent pseudospin-1 Dirac-Weyl Hamiltonian \cite{Mag_Suscp, THESIS}.

In the following, we shall derive an expression for the effective Hamiltonian corresponding to an irradiated narrow $\alpha$-QR of radius $R$. To do so, we begin with the following Hamiltonian appropriate for an $\alpha$-$T_3$ lattice subjected to a time-periodic electromagnetic radiation,
 \begin{eqnarray}\label{Ham_2D}
 H=v_F(\xi \pi_x S_x+ \pi_y S_y),
 \end{eqnarray}
where $v_F$ is the Fermi velocity, $\xi=\pm 1$ is the valley index, and $S_x$ and $S_y$ are the pseudospin operators associated with an $\alpha$-$T_3$ lattice given as
\begin{eqnarray}
S_x=\begin{pmatrix}
    0 & \cos\phi & 0\\
    \cos\phi & 0 & \sin\phi\\
    0 & \sin\phi &0
\end{pmatrix}~~~~\mbox{and}~~~~\nonumber\\
S_y=\begin{pmatrix}
    0 & -i\cos\phi & 0\\
    i\cos\phi & 0 & -i\sin\phi\\
    0 & i\sin\phi &0
\end{pmatrix}
\end{eqnarray}
with $\phi=\arctan(\alpha)$. $\pi_i$ in Eq.~\eqref{Ham_2D} can be identified as the $i$-th  component ($i=x,y$) of the canonical momentum 
${\bm \pi}= \bm p +e\bm A$, where $\bm p$ is momentum and $\bm A$ is the vector potential $\bm A=A_0[l\cos(\omega t), \;\sin(\omega t)]$ ($l=\pm 1$ is the helicity index). In the polar coordinates $(r,\theta)$, we write Eq. \eqref{Ham_2D} as
\begin{eqnarray}\label{Ham2D_p}
 H=-i\hbar v_F\Big(S_r^\xi\frac{\partial}{\partial r}-\frac{1}{r}S_\theta^\xi\frac{\partial}{\partial\theta}\Big)
 +ev_F(\xi A_xS_x+A_yS_y),
\end{eqnarray}
where $S_r^\xi$ and $S_\theta^\xi$ are defined as
$S_r^\xi=\xi S_x\cos\theta+S_y\sin\theta$ and
$S_\theta^\xi=\xi S_x\sin\theta-S_y\cos\theta$.

In the limit of ideal quantum ring of radius $R$, one has to replace $\partial/\partial r$ and $r$ in Eq.~\eqref{Ham2D_p} by $-1/(2R)$ and $R$, respectively, \cite{GQR_AB_Th1, Islam2023, Meijer} in order to obtain the corresponding Hamiltonian for the ring. Therefore, after these substitutions, the ring Hamiltonian can be written as
\begin{eqnarray}\label{Ham_2D_Ir}
H_{R}=H_0+V e^{i\omega t}+V^\dagger e^{-i\omega t},    
\end{eqnarray}
where 
\begin{eqnarray}
&&H_0=i\hbar \frac{v_F}{R}\Big(\frac{S_r^\xi}{2}+S_\theta^\xi\frac{\partial}{\partial\theta}\Big)
~~\mbox{and}\nonumber\\
&&V=\frac{ev_FA_0}{2}(\xi l S_x-iS_y).\nonumber
\end{eqnarray}
Note that static part $H_0$ in Eq.~\eqref{Ham_2D_Ir} is the Hamiltonian for the quantum ring in the absence of any external radiation and the periodic term $V$ is emerged due to the radiation.

In the high-frequency regime, the Floquet–Magnus expansion \cite{Casas, Goldman, Eckardt, Kozin2018} can be employed to derive the following effective time-independent Hamiltonian
\begin{eqnarray}
H_{\rm eff}=H_0+\frac{[V,V^\dagger]}{\hbar\omega}+\frac{[[V,H_0],V^\dagger]+{\rm h.c.}}{2(\hbar\omega)^2}+... .
\end{eqnarray}

Using the expressions of $H_0$ and $V$, it is straightforward to obtain the effective Hamiltonian as
\begin{eqnarray}\label{Ring_Ham}
H_{\rm eff}=\Big(1-\frac{\chi^2}{4}\Big)H_0-\frac{\xi l\hbar\omega\chi^2}{2}S_z,
\end{eqnarray}
where $\chi=ev_FA_0/(\hbar\omega)$, a dimensionless quantity and $S_z=-i[S_x, S_y]$. The effect of the radiation on the quantum ring is essentially two fold. Firstly, it renormalizes the unperturbed Hamiltonian of the ring. Secondly, it introduces a mass term in the effective Hamiltonian. In matrix form, Eq.~\eqref{Ring_Ham} can be rewritten as

\begin{eqnarray}
H_{\rm eff}=\frac{\hbar v_F}{R}\begin{pmatrix}
    -\beta_{\xi}\cos^2\phi & i\gamma \cos\phi\, \hat{\Theta}_\xi^+ & 0\\
    i\gamma \cos\phi\, \hat{\Theta}_\xi^- & \beta_{\xi}\cos(2\phi) & i\gamma \sin\phi\, \hat{\Theta}_\xi^+\\
    0 & i\gamma \sin\phi\, \hat{\Theta}_\xi^- &\beta_{\xi}\sin^2\phi
\end{pmatrix},
\end{eqnarray}
where $\beta_{\xi}=\xi l\chi^2\omega R/v_F$, 
$\gamma=1-\chi^2/4$, and the $\hat{\Theta}_\xi^\pm$ operators are given by
\begin{eqnarray}
\hat{\Theta}_\xi^\pm=e^{\mp i\xi\theta}\left(\frac{\xi}{2}\pm i\frac{\partial}{\partial\theta}\right).
\end{eqnarray}

To diagonalize the effective Hamiltonian we consider the following ansatz for the eigenspinors
\begin{eqnarray}
\psi_m^\xi(\theta)=\frac{1}{\sqrt{2\pi}}\begin{pmatrix}
    \psi_1\,e^{i(m-\xi)\theta}\\
    \psi_2\,e^{im\theta}\\
    \psi_3\,e^{i(m+\xi)\theta}
\end{pmatrix},
\end{eqnarray}
where the integer $m$ is the angular momentum quantum number. Inserting 
$\psi_m^\xi(\theta)$ into the Schr\"{o}dinger equation 
$H_{\rm eff}\,\psi_m^\xi(\theta)=E\,\psi_m^\xi(\theta)$,
we arrive at the following eigenvalue equation
\begin{eqnarray}
h_{\rm eff}
\begin{pmatrix}
    \psi_1\\
    \psi_2\\
    \psi_3
\end{pmatrix}=\varepsilon \begin{pmatrix}
    \psi_1\\
    \psi_2\\
    \psi_3
\end{pmatrix},
\end{eqnarray}
with
\begin{eqnarray}
\resizebox{\linewidth}{!}{%
$h_{\rm eff}=
\begin{pmatrix}
    -\beta_{\xi}\cos^2\phi & -i\gamma\cos\phi\,(m-\frac{\xi}{2}) & 0\\
i\gamma\cos\phi\,(m-\frac{\xi}{2}) & \beta_{\xi}\cos(2\phi) & -i\gamma\sin\phi\,(m+\frac{\xi}{2})\\
0 & i\gamma\sin\phi\,(m+\frac{\xi}{2}) & \beta_{\xi}\sin^2\phi
\end{pmatrix}$}.\nonumber
\end{eqnarray}

The "rescaled" quasienergy eigenvalue, 
$\varepsilon=ER/(\hbar v_F)$, is  obtained as
\begin{equation}\label{Eigen_en}
\resizebox{0.88\linewidth}{!}{%
$\varepsilon_{n,m}^{\xi}=2\sqrt{\frac{-p_m^\xi}{3}} \cos \Bigg[\frac{1}{3}\arccos\Bigg(\frac{3q_m^\xi}{2p_m^\xi}\sqrt{\frac{-3}{p_m^\xi}}\Bigg)-\frac{2\pi n}{3}\Bigg]$},
\end{equation}
where
\begin{eqnarray}\label{pnm}
p_m^\xi=&-&\Big[\big\{\cos^2(2\phi)+\frac{1}{4}\sin^2(2\phi)\big\}\beta_{\xi}^2\nonumber\\
&+&\gamma^2\big\{m^2+\frac{1}{4}-m\xi\cos(2\phi)\big\}\Big]
\end{eqnarray}
and 
\begin{eqnarray}\label{qnm}
q_m^\xi=\frac{\beta_{\xi}}{2}\Bigg[\frac{\beta_{\xi}^2}{2}\sin^2(2\phi)\cos(2\phi)- m\xi\gamma^2\sin^2(2\phi)\Bigg],
\end{eqnarray}
with $n=0, 1,$ and $2$.
Here the index $n$ refers to the three quasienergy "branches", each of which hosts a number of sub-levels characterized by the index $m$. Therefore, we adopt the following terminology such that $n=0$, $1$, and $2$ represent the upper branch (UB), middle branch (MB), and lower branch (LB), respectively.

The complete normalized eigenspinor is also calculated as
\begin{eqnarray}
\psi_{n,m}^{\xi}(\theta)=\frac{1}{\sqrt{2\pi N_{n,m}^{\xi}}}\begin{pmatrix}
    -\frac{i\gamma\cos\phi\,(m-\frac{\xi}{2})}{\varepsilon_{n,m}^{\xi}+\beta_{\xi}\cos^2\phi}\,e^{i(m-\xi)\theta}\\
    e^{im\theta}\\
    \frac{i\gamma\sin\phi\,(m+\frac{\xi}{2})}{\varepsilon_{n,m}^{\xi}-\beta_{\xi}\sin^2\phi}\,e^{i(m+\xi)\theta},
\end{pmatrix},
\end{eqnarray}
where 
\begin{eqnarray}
\resizebox{0.9\linewidth}{!}{%
$N_{n,m}^{\xi }=1+\gamma^2\Bigg[\frac{\cos^2\phi\,(m-\frac{\xi}{2})^2}{(\varepsilon_{n,m}^{\xi}+\beta_{\xi}\cos^2\phi)^2}+\frac{\sin^2\phi\,(m+\frac{\xi}{2})^2}{(\varepsilon_{n,m}^{\xi}-\beta_{\xi}\sin^2\phi)^2}\Bigg]$}.
\end{eqnarray}

From Eq. \eqref{qnm}, it is clear that $q_m^\xi$ vanishes in the limit $\beta_\xi\to 0$. Therefore, Eq.~\eqref{Eigen_en}  correctly reproduces the known results reported in Ref. \cite{Islam2023} for the energy spectra of a static $\alpha$-QR.

\begin{figure}
\centering
\includegraphics[width=\linewidth]{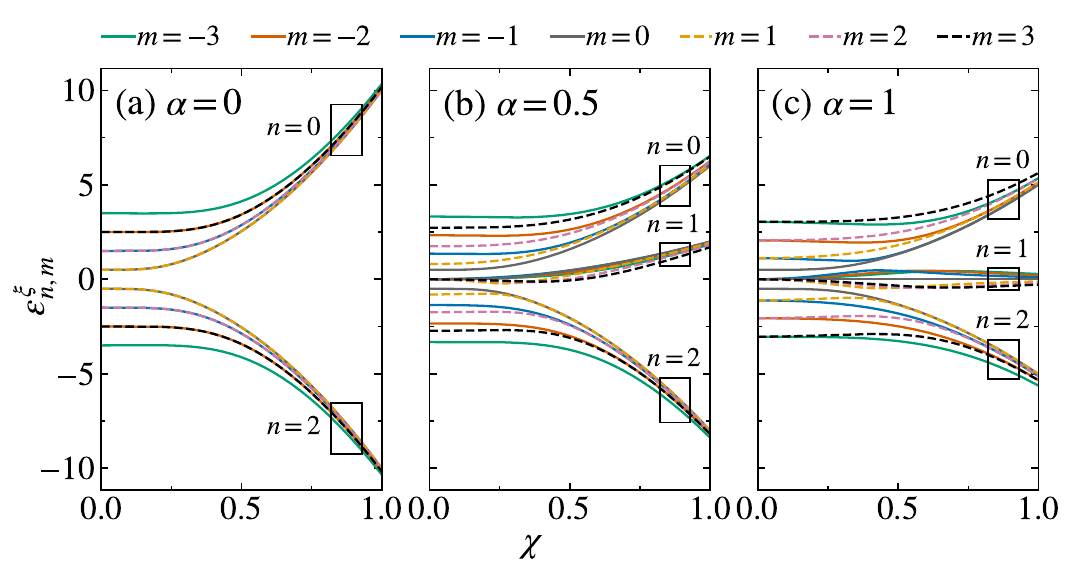}
\caption{The quasienergy spectrum, $\varepsilon_{n,m}^{\xi}$, as a function of $\chi$ in the $K$ valley for (a) $\alpha=0$, (b) $\alpha=0.5$, and (c) $\alpha=1$. We consider the following parameters for our calculations: $R=100$ nm, $\omega=10^{14}$ rad/s, $l=+1$, and $v_F=10^6$ m/s. This choice of parameters will be maintained throughout this manuscript.}
\label{fig:energy_vs_chi}
\end{figure}

In Fig.~\ref{fig:energy_vs_chi}, we illustrate the effect of external radiation on a few quasienergy levels, with $m$ ranging from $-3$ to $+3$, for three different values of $\alpha$, namely, $\alpha=0$, $0.5$, and $1$. We consider only the $K$ valley, as the physics of the $K^\prime$ valley is analogous and will be mentioned later. We restrict the value of $\chi$ to $\chi \leq 1$ to ensure the validity of the Floquet-Magnus expansion. For quasienergy levels with smaller values of $m$, the effect of radiation becomes noticeable for $\chi>0.2$. In contrast, for levels with larger $m$, a noticeable radiation induced modification requires a further increase in  $\chi$. Thus, the radiation strength required to produce an appreciable change in the quasienergy levels increases with $m$. Let us now discuss the features of quasienergy spectra in the limiting cases, i.e., $\alpha=0$ and  $\alpha=1$ as well as the intermediate  $0<\alpha<1$ case. 

\underline{$\bm{\alpha=0}$}: 
As shown in Fig.~\ref{fig:energy_vs_chi}(a), the quasienergy spectrum exhibits a series of degeneracies between the pairs of levels with $m=(0,1)$, $(2,-1)$, $(3,-2)$, and so on. Notably, these degeneracies are already present in the absence of external radiation \cite{GQR_AB_Th1}. Thus, for a GQR, although off-resonant radiation substantially modifies the quasienergy spectrum, it does not lift these intrinsic degeneracies. The persistence of these degeneracies can be understood more clearly from the analytical expression for the quasienergy spectrum. For $\alpha=0$, the quantity $q_m^\xi$ vanishes, and Eq.~\eqref{Eigen_en} reduces to
\begin{eqnarray}\label{quasi_grph}
\varepsilon_{0,m}^\xi
=\sqrt{\beta_\xi^2+\gamma^2\left(m-\frac{\xi}{2}\right)^2}
=-\varepsilon_{2,m}^\xi .
\label{eq:quasi_GQR}
\end{eqnarray}
The radiation introduces an effective gap term $\beta_\xi^2$, which is independent of the valley index $\xi$, while the factor $\gamma^2$ originates from the renormalization of the Fermi velocity. From Eq. \eqref{eq:quasi_GQR}, it is evident that the energy levels corresponding to $m$ and $m^\prime$ become degenerate when the condition $m+m^\prime=\xi$ is satisfied.

\underline{$\bm{\alpha=1}$}: 
In this case $p_m^\xi$ and $q_m^\xi$ take the following forms:
\begin{eqnarray}
p_m^\xi=-\left[\frac{\beta_\xi^2}{4}+\gamma^2\left(m^2+\frac{1}{4}\right)\right]~~\mbox{and}~~ 
q_m^\xi=-\frac{m\gamma^2}{2}\xi\beta_\xi.\nonumber
\end{eqnarray}
Since $\beta_\xi^2$ and $\xi\beta_\xi$ do not depend on $\xi$, both $p_m^\xi$ and $q_m^\xi$, and consequently the quasienergy 
$\varepsilon_{n,m}^\xi$ [Eq. \eqref{Eigen_en}], are also $\xi$-independent. Thus, the valley degeneracy of the quasienergy spectrum persists even in the presence of off-resonant radiation. In the absence of radiation $q_m^\xi$ vanishes, which further simplifies the quasienergy spectrum as \cite{Islam2023}:
\begin{eqnarray}\label{quasi_GQR}
\varepsilon_{0,m}^\xi
=\sqrt{m^2+\frac{1}{4}}
=-\varepsilon_{2,m}^\xi~~\mbox{and}~~\varepsilon_{1,m}^\xi=0.\nonumber
\end{eqnarray}
The energy levels of the static system exhibit degeneracy between the $m$ and $-m$ states ($m\neq0$) in both the UB ($n=0$) and LB ($n=2$), whereas the MB ($n=1$) states are highly degenerate at zero energy. As shown in Fig. \ref{fig:energy_vs_chi}(c), the radiation lifts these degeneracies for moderate values of $\chi\sim0.3$. In particular, the degeneracy of the MB states is also lifted. While the $m=0$ state in the MB remains unaffected by the radiation, the $m=0$ states in both the LB and UB are significantly modified. This can also be understood analytically. For $m=0$, we have $p_m^\xi=-(\beta_\xi^2+\gamma^2)/4$ and $q_m^\xi=0$. It then follows directly from  Eq. \eqref{Eigen_en} that 
\begin{eqnarray}
\varepsilon_{0,0}^\xi
=\frac{1}{2}\sqrt{\beta_\xi^2+\gamma^2}
=-\varepsilon_{2,0}^\xi~~\mbox{and}~~\varepsilon_{1,0}^\xi=0.\nonumber
\end{eqnarray}

\underline{$0<\alpha<1$}: In the static case, all energy levels in the UB and LB are nondegenerate, whereas the zero energy states in the MB are highly degenerate for $0<\alpha<1$ \cite{Islam2023}. The application of external radiation with moderate $\chi$ significantly modifies the quasienergy levels in the UB and LB as shown in Fig. \ref{fig:energy_vs_chi}(b), where we consider $\alpha=0.5$. Remarkably, it also lifts the degeneracy of the MB states.
  
\section{Longitudinal Conductivity}
\label{sec:long_cond}
We have seen, in the last section, that an external high-frequency radiation significantly modifies the energy spectrum of the $\alpha$-QR. To quantify these modifications, we subject the irradiated system to an additional, relatively weak, linearly polarized probe field of frequency $\Omega$. Without any loss of generality, the polarization of the probe field is assumed to be along the $x$-direction. In this section, we primarily investigate the optical absorption response of the quantum ring to the applied probe field.

Within the framework of the Kubo formalism, the longitudinal conductivity is given by \cite{Kozin2018}
\begin{eqnarray}
\sigma_{xx}=\frac{\hbar e^2}{i\pi R^2}\lim_{\eta \to 0^+}\sum_{\zeta,\zeta^\prime}\frac{\big[f(E_{\zeta^\prime})-f(E_{\zeta})\big]\vert \langle\psi_{\zeta^\prime}\vert v_x\vert \psi_\zeta\rangle\vert^2}{(E_{\zeta^\prime}-E_\zeta)(E_{\zeta^\prime}-E_\zeta+\hbar\Omega+i\eta)},
\end{eqnarray}
where the index $\zeta$ represents a set of all the quantum numbers i.e., $\zeta\equiv (n, m, \xi)$, $v_x$ is the $x$-component of the velocity operator, $\eta$ describes the broadening of the energy levels arising from the finite electron relaxation time $\tau$, given by $\eta=\hbar/\tau$, and $f(E_\zeta)$ is the usual Fermi-Dirac distribution function. As we consider a narrow quantum ring with smooth boundaries, the valley scattering can be neglected. 
Therefore, $\zeta\to\zeta^\prime$ transition reads $(n,m,\xi)\to (n^\prime, m^\prime,\xi)$. The real part of the longitudinal conductivity is given by
\begin{eqnarray}\label{Real_Sigma}
{\rm Re}(\sigma_{xx})&=&\frac{\hbar e^2}{\pi R^2}\sum_{\zeta,\zeta^\prime}\frac{\big[f(E_{\zeta^\prime})-f(E_{\zeta})\big]}{(E_{\zeta}-E_{\zeta^\prime})}\vert \langle\psi_{\zeta^\prime}\vert v_x\vert \psi_\zeta\rangle\vert^2\nonumber\\
&\times&\lim_{\eta \to 0^+}\frac{\eta}{(E_\zeta-E_{\zeta^\prime}-\hbar\Omega)^2+\eta^2}.
\end{eqnarray}

The square of the matrix element of the velocity operator is obtained as
\begin{eqnarray}
\label{Eq:mat_ele}
|\langle\psi_{\zeta^\prime}\vert v_x\vert \psi_\zeta\rangle\vert^2&=&\frac{\gamma^2 v_F^2}{N_{n,m}^\xi N_{n^\prime,m^\prime}^\xi}\Big[\Big(A_{n,n^\prime}^{m,m^\prime,\xi}\Big)^2\delta_{m^\prime,m+\xi}\nonumber\\
&+&\Big(B_{n,n^\prime}^{m,m^\prime,\xi}\Big)^2\delta_{m^\prime,m-\xi}\Big],
\end{eqnarray}
where 
\begin{eqnarray}
&&A_{n,n^\prime}^{m,m^\prime,\xi}=\frac{(m^\prime-\frac{\xi}{2})\cos^2\phi}{\varepsilon_{n^\prime,m^\prime}^\xi+\beta_\xi\cos^2\phi}+\frac{(m+\frac{\xi}{2})\sin^2\phi}{\varepsilon_{n,m}^\xi-\beta_\xi\sin^2\phi}\nonumber\\
&&B_{n,n^\prime}^{m,m^\prime,\xi}=\frac{(m-\frac{\xi}{2})\cos^2\phi}{\varepsilon_{n,m}^\xi+\beta_\xi\cos^2\phi}+\frac{(m^\prime+\frac{\xi}{2})\sin^2\phi}{\varepsilon_{n^\prime,m^\prime}^\xi-\beta_\xi\sin^2\phi}.\nonumber
\end{eqnarray}

From Eq. \eqref{Real_Sigma}, we write the longitudinal conductivity at a particular valley $\xi$ as
\begin{eqnarray}\label{Real_Sigma1}
{\rm Re}(\sigma_{xx}^\xi)&=&\frac{2e^2}{h}\gamma^2\sum_{n,n^\prime,m,m^\prime}\frac{\big[f(\varepsilon_{n^\prime,m^\prime}^\xi)-f(\varepsilon_{n,m}^\xi)\big]}{N_{n,m}^\xi N_{n^\prime,m^\prime}^\xi(\varepsilon_{n,m}^\xi-\varepsilon_{n^\prime,m^\prime}^\xi)}\nonumber\\
&\times&
\Big[\Big(A_{n,n^\prime}^{m,m^\prime,\xi}\Big)^2\delta_{m^\prime,m+\xi}
+\Big(B_{n,n^\prime}^{m,m^\prime,\xi}\Big)^2\delta_{m^\prime,m-\xi}\Big]
\nonumber\\
&\times&
\lim_{\bar{\eta} \to 0^+}\frac{\bar{\eta}}{(\varepsilon_{n,m}^\xi-\varepsilon_{n^\prime,m^\prime}^\xi-\bar{\Omega})^2+{\bar{\eta}}^2},
\end{eqnarray}
where $\bar{\Omega}=\Omega R/v_F$ and $\bar{\eta}=\eta R/(\hbar v_F)$.

The Kronecker delta symbols appearing in Eq.~\eqref{Eq:mat_ele} impose two distinct angular momentum selection rules, $m^\prime=m+\xi$ and $m^\prime=m-\xi$, associated with the $``A"$ and $``B"$ matrix elements, respectively. Therefore, we identify two optical channels as
\begin{align*}
    A\text{-channel}:&\qquad \Delta m=+\xi,\\
    B\text{-channel}:&\qquad \Delta m=-\xi.
\end{align*}
The valley dependence of the selection rule originates from the distinct pseudospin textures of the two valleys, which modify the angular structure of the electronic wavefunctions, and consequently, the transition matrix elements. The valley index 
$\xi$ therefore leads to different coupling of the electronic states with the optical field. As a result, both interbranch $(n\to n^\prime)$ and intrabranch $(n\to n)$ transitions are allowed, with their selection governed by the valley index.

It is important to note, however, that these selection rules determine whether a transition is symmetry allowed but do not by themselves determine the magnitude of the optical response. The transition strength is instead governed by the corresponding velocity matrix element, which depends on the internal spinor structure as well as the normalization of both the initial and final states. 
For convenience, we define the channel resolved optical weights as
\begin{eqnarray}
\mathcal{W}_{+} = \frac{\gamma^2} {N_{n,m}^{\xi}N_{n',m+\xi}^{\xi}} \left| A_{n,n'}^{m,m+\xi,\xi} \right|^2
\end{eqnarray}
and 
\begin{eqnarray}
\mathcal{W}_{-} = \frac{\gamma^2} {N_{n,m}^{\xi}N_{n',m-\xi}^{\xi}} \left| B_{n,n'}^{m,m-\xi,\xi} \right|^2,
\end{eqnarray}
corresponding to $\Delta m=+\xi$ and $\Delta m=-\xi$, respectively. These quantities determine the oscillator strength carried by the two symmetry allowed optical channels. Using the appropriate selection rules, one obtains
\begin{eqnarray}\label{matA}
\resizebox{0.89\linewidth}{!}{%
$A_{n,n'}^{m,m+\xi,\xi}  = \left(m+\frac{\xi}{2}\right) \left[ \frac{\varepsilon_{n,m}^{\xi}\cos^2\phi + \varepsilon_{n',m+\xi}^{\xi}\sin^2\phi} {(\varepsilon_{n',m+\xi}^{\xi} + \beta_\xi\cos^2\phi) (\varepsilon_{n,m}^{\xi} - \beta_\xi\sin^2\phi)} \right]$}
\end{eqnarray}
and
\begin{eqnarray}\label{matB}
\resizebox{0.89\linewidth}{!}{%
$
B_{n,n'}^{m,m-\xi,\xi}  = \left(m-\frac{\xi}{2}\right) \left[ \frac{\varepsilon_{n,m}^{\xi}\sin^2\phi + \varepsilon_{n',m-\xi}^{\xi}\cos^2\phi} {(\varepsilon_{n',m-\xi}^{\xi} - \beta_\xi\sin^2\phi)(\varepsilon_{n,m}^{\xi} +\beta_\xi\cos^2\phi)}\right]$}.
\end{eqnarray}

These expressions show that the two angular momentum channels, in general, are not optically equivalent. The relative contributions of the spinor components are governed by $\alpha$, while the irradiation parameter $\beta_\xi$ and the associated eigenenergies further influence the transition matrix elements. Accordingly, one can classify an allowed transition as \emph{strong} or \emph{weak} depending on whether its normalized weight, $\mathcal{W}_{+}$ or $\mathcal{W}_{-}$, is appreciable or suppressed, respectively. This strong or weak character originates from the internal spinor structure. Note that this classification is not restricted to the irradiated system. Even in the absence of irradiation a finite value of $\alpha$ changes the relative weights of the spinor components and can produce a substantial difference between the two optical channels. Irradiation provides an additional control parameter. It can shift the optical resonances and independently, redistribute oscillator strength between the two symmetry allowed angular momentum channels. In particular, because $\beta_\xi\propto\xi l$, the redistribution of the optical weights can depend on both the valley and helicity indices of the irradiation. Reversing either $\xi$ or $l$ changes the sign of $\beta_\xi$ and consequently modifies the relative
weights of the $A$ and $B$ channels. Thus, the strong/weak contrast may provide a natural route through which the optical response
can acquire valley and helicity dependent characteristics.

\section{Results and Discussions}
\label{sec:results}
Here, we discuss the behavior of the real part of the longitudinal optical conductivity as a function of the probe frequency for the limiting cases, namely,  $\alpha=0$ and $\alpha=1$. The key features of the intermediate regime, $0<\alpha<1$, will be mentioned qualitatively.

\subsection{$\alpha=0$}

\begin{figure}
    \centering
    \includegraphics[width=\linewidth]{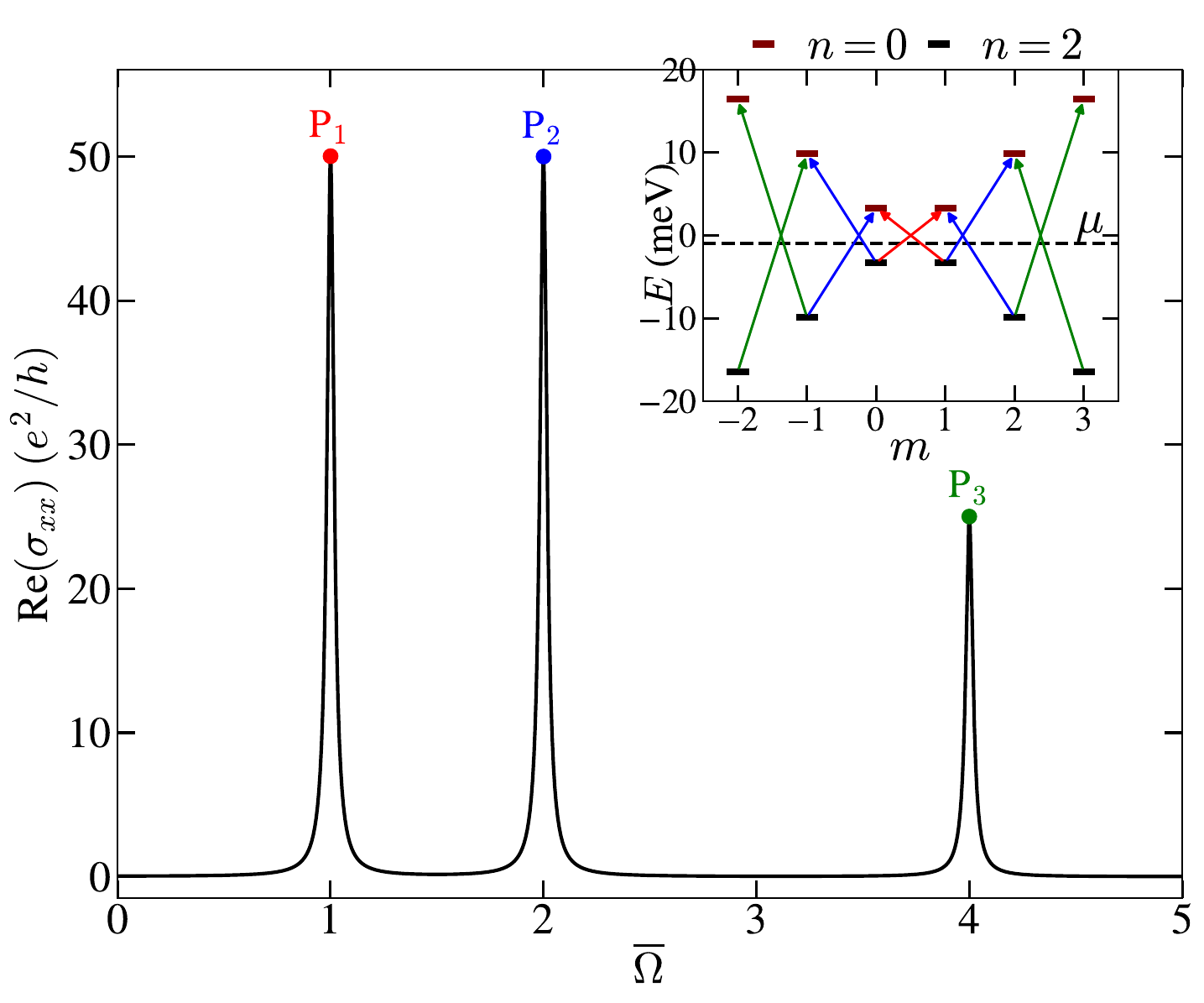}
    \caption{$\mathrm{Re}(\sigma_{xx})$ as a function of the dimensionless probe frequency
    $\bar{\Omega}$ for $\alpha=0$ in the absence of irradiation. Three dominant absorption resonances, labeled $P_1, P_2$, and $P_3$, appear at $\bar{\Omega} = 1, 2$, and $4$, respectively. The inset shows a few discrete energy levels characterized by the quantum number $m$ in the LB and UB. The dashed horizontal line denotes the chemical potential, which we fix to $\mu=-1$ meV. Colored arrows indicate the optically allowed interbranch transitions satisfying the selection rule $m^\prime =m\pm 1$. The resonance peaks $P_1$, $P_2$, and $P_3$ correspond to groups of degenerate LB$\to$UB transitions with excitation energies $\varepsilon_i-\varepsilon_f=1, 2$, and 4, respectively, as indicated by the arrows. We also consider $\tau=5$ ps.}
    \label{fig:sigma_alpha_0_chi_0}
\end{figure}

Figure \ref{fig:sigma_alpha_0_chi_0} illustrates $\Re(\sigma_{xx})$ as a function of $\bar\Omega$ in the absence of irradiation ($\chi=0$) for the $K$ valley.  In this case,  the discrete spectrum reduces to 
$\varepsilon_{0,m}=|m-1/2|$ and $\varepsilon_{2,m}=-|m-1/2|$, which is shown in the inset. We fix the chemical potential to $\mu=-1$ meV so that all the states in the LB are occupied and that in the UB remain empty, thereby allowing interbranch [$(n,m)\to (n^\prime, m\pm 1)$] optical absorption while suppressing the intrabranch [$(n,m)\to (n, m\pm1)$] contribution. Here and henceforth, we suppress the valley index $\xi$, as we focus on a particular valley. The physics of the other valley is analogous. The longitudinal conductivity exhibits resonances at 
$\bar\Omega=1,2,$ and $4$, corresponding to a number of symmetry allowed interbranch transitions $(n, m)\to (n^\prime, m\pm1)$, as illustrated by the arrows in the inset. For example, the first resonance peak $P_1$ originates from the following transitions: 
$(2, 0)\to (0,1)$ ($A$-channel) and $(2, 1)\to (0,0)$ ($B$-channel). Similarly, the second peak $P_2$ contains two $A$-channel transitions, namely, $(2,-1)\to (0,0)$ and $(2,1)\to (0,2)$ as well as two $B$-channel transitions such as $(2,0)\to (0,-1)$ and $(2,2)\to (0,1)$. Similarly, the third peak $P_3$ also consists of two $A$-channel and two $B$-channel transitions as shown in the inset. For all these transition peaks $\mathcal{W}_-=\mathcal{W}_+$.
The comparable heights of $P_1$ and $P_2$, along with the approximately twofold reduction in the height of $P_3$, result from the combined effects of transition degeneracy and the $1/(\varepsilon_i-\varepsilon_f)$ factor appearing in 
Eq. \eqref{Real_Sigma}.

\begin{figure}
    \centering
    \includegraphics[width=\linewidth]{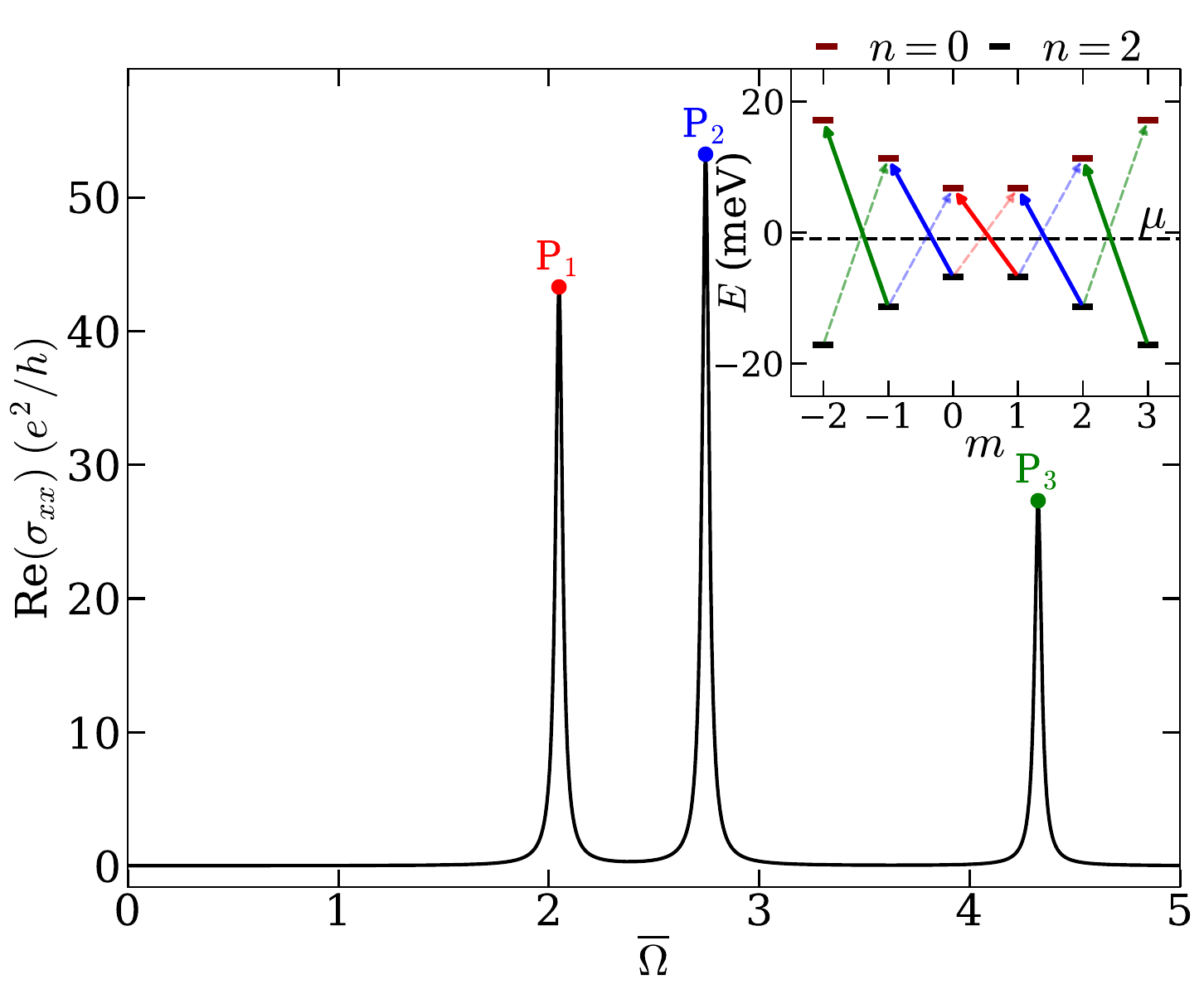}
    \caption{Same as Fig. \ref{fig:sigma_alpha_0_chi_0}, but in the presence of irradiation with $\chi=0.3$. The inset shows the quasienergy levels, with solid and faded dashed arrows denoting optically strong and weak interbranch transitions, respectively, that satisfy the selection rule $m^\prime=m\pm1$.}
    \label{fig:sigma_alpha_0_chi_0.3}
\end{figure}

\begin{figure}
    \centering
    \includegraphics[width=\linewidth]{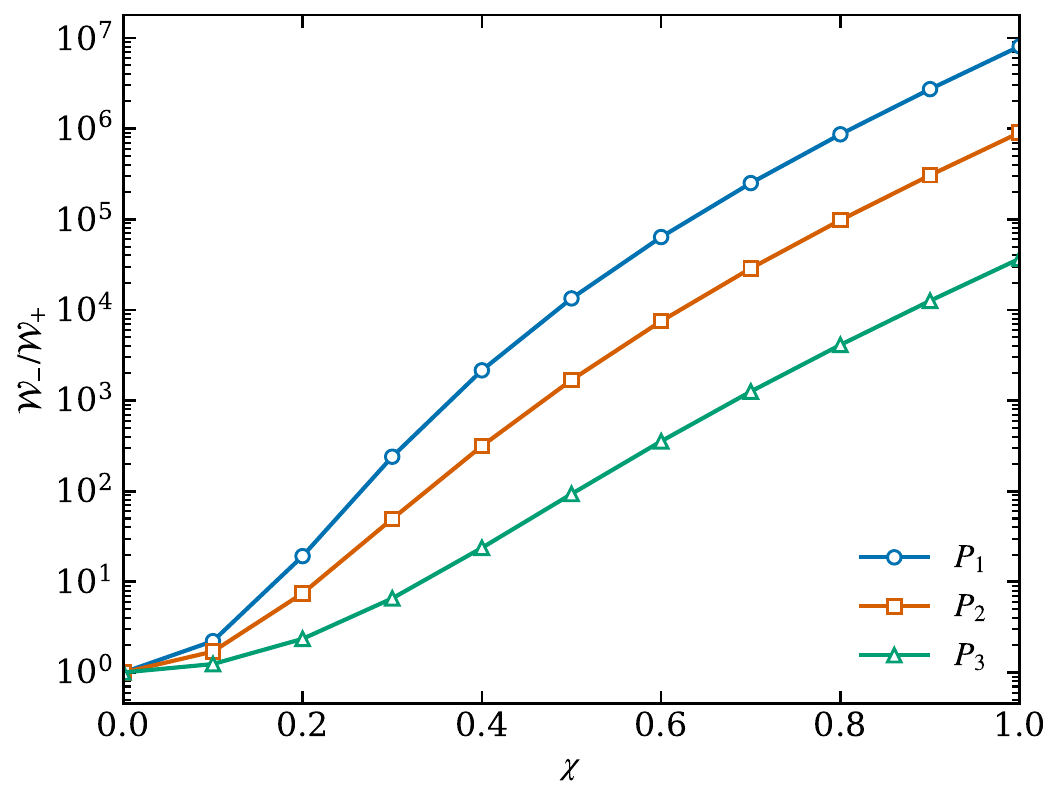}
    \caption{The channel resolved optical weight ratio  $\mathcal{W_-}/\mathcal{W_+}$ (in log scale) as a function of $\chi$ for $\alpha=0$. }
    \label{fig:weight_alpha0}
\end{figure}

Figure~\ref{fig:sigma_alpha_0_chi_0.3} shows the variation of $\Re(\sigma_{xx})$ with the probe frequency in the presence of the off-resonant circularly polarized light with $l=+1$ and $\chi=0.3$. Compared with the zero radiation case, the irradiation reconstructs the interbranch level separations and consequently shifts the optical resonances. However, the optical resonance peaks originate from interbranch transitions between the quasienergy levels, as in the zero-radiation case, although their positions are shifted by irradiation. The arrows in the inset of Fig. \ref{fig:sigma_alpha_0_chi_0.3} indicate the interbranch transitions governed by the selection rules $m^\prime=m\pm 1$. Although both angular momentum channels are formally allowed, their optical weights become strongly asymmetric. In particular, the $B$-channel transitions ($\Delta m=-1$) are optically dominant (strong) and are indicated by solid arrows, whereas the corresponding $A$-channel transitions ($\Delta m=+1$) are significantly suppressed (weak) and are represented by faded dashed arrows. Figure \ref{fig:weight_alpha0} illustrates the evolution of the channel asymmetry as a function of $\chi$ for the three resonance peaks $P_1$, $P_2$, and $P_3$. As $\chi$ increases, the channel asymmetry becomes more pronounced, with the contribution from one channel being significantly suppressed while the other channel dominates. The asymmetry is most pronounced for $P_1$ and gradually decreases for $P_2$ and $P_3$, indicating that the relative contributions of the two channels become more comparable for higher order peaks.

The origin of this asymmetry can be understood directly from the normalized velocity matrix element weights. Redefining the quasienergy in Eq. \eqref{quasi_grph} as $\varepsilon_{0,m}^\xi=\lambda_m^\xi=-\varepsilon_{2,m}^{\xi}$, we obtain, the two channel resolved
optical weights as
\begin{align}
\mathcal{W}_{\pm} &= \frac{ (\lambda_i^\xi\mp \beta_\xi) (\lambda_f^\xi \mp \beta_\xi)}{4\lambda_i^\xi\lambda_f^\xi},
\end{align}
corresponding to the interbranch optical transitions $i \equiv (n, m)\to f \equiv (n^\prime, m\pm \xi)$. Since $\xi=+1$ and $l=+1$ for the present scenario, we have $\beta_\xi>0$. Thererfore, $\mathcal{W}_- > \mathcal{W}_+$, i.e., the two symmetry allowed transitions can carry substantially different optical weights in the presence of off-resonant radiation. Note that these channel resolved optical weights become identical in the limit $\beta_\xi = 0$ as discussed earlier. Irradiation therefore acts as an optical channel selector, it does not introduce a new selection rule, but redistributes the oscillator strength between the two already allowed angular momentum channels. 

\subsection{$\alpha=1$}
\begin{figure}
    \centering
    \includegraphics[width=\linewidth]{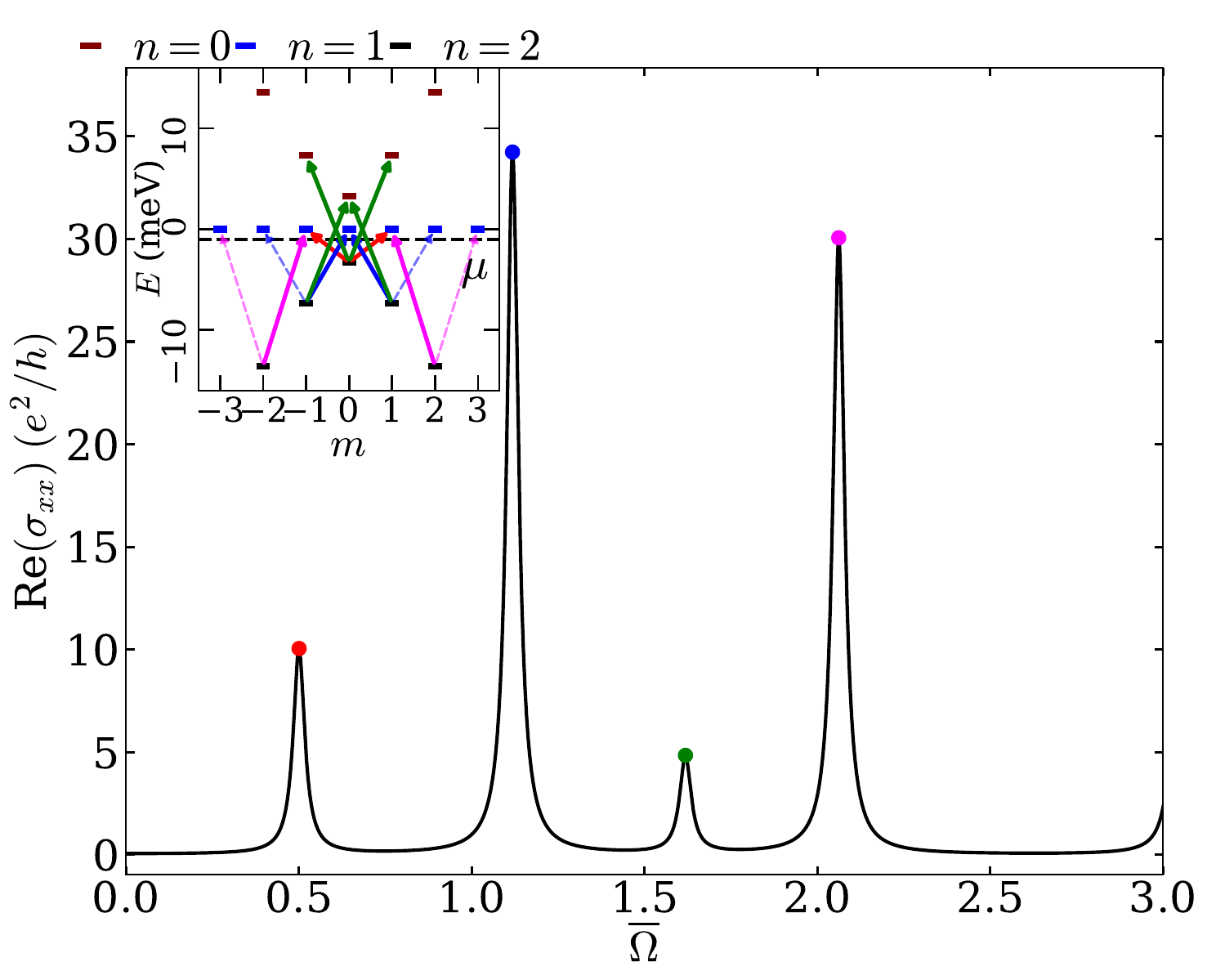}
    \caption{$\mathrm{Re}(\sigma_{xx})$ as a function of the probe frequency $\bar{\Omega}$ for 
    $\alpha=1.0$ in the absence of irradiation ($\chi=0$) at the K valley ($\xi=1$). The inset shows the corresponding discrete energy spectrum along with the degenerate transitions indicated by the colored arrows, satisfying the selection rules $\Delta m=\pm 1$.}
\label{fig:sigma_alpha_1.0_chi_0.0}
\end{figure}

In the absence of irradiation, for $\alpha=1$, the system possesses a highly degenerate zero energy MB, while the LB and UB are symmetrically positioned about the MB and remain valley degenerate. Consequently, optical transitions from the LB to the MB and UB are allowed, provided that all states in the LB are occupied. The resulting conductivity spectrum, shown in Fig. \ref{fig:sigma_alpha_1.0_chi_0.0}, can be understood in terms of the corresponding transition energies and optical matrix elements.

The first peak at $\bar{\Omega}\simeq0.50$ originates from the LB$\rightarrow$MB transitions $(2,0)\rightarrow(1,\pm1)$. The two transitions are optically degenerate and have identical optical weights, $\mathcal{W}_{\pm}=0.025$. The second peak at $\bar{\Omega}\simeq1.12$ also arises from LB$\rightarrow$MB transitions, but in this case the degenerate transition channels do not carry equal spectral weight. The transitions $(2,\mp1)\rightarrow(1,0)$ have $\mathcal{W}_{\pm}=0.125$, whereas $(2,1)\rightarrow(1,2)$ and $(2,-1)\rightarrow(1,-2)$ have the smaller weight $\mathcal{W}_{\pm}=0.066$. 
In contrast, the resonance at $\bar{\Omega}\simeq1.618$ originates from direct LB$\rightarrow$UB transitions and is therefore distinct from the preceding LB$\rightarrow$MB resonances. The four degenerate channels, $(2,\mp1)\rightarrow(0,0)$ and $(2,0)\rightarrow(0,\pm1)$, contribute with equal optical weights, $\mathcal{W}_{\pm}=0.019$. Finally, the highest energy peak shown in the spectrum is produced by the LB$\rightarrow$MB transitions:  $(2,-2)\rightarrow(1,-1)$ and $(2,2)\rightarrow(1,1)$ with $\mathcal{W}_{\pm}=0.225$ and $(2,2)\to (1,3)$ and $(2,-2)\to (1,-3)$ with $\mathcal{W}_\pm=0.084$. These results demonstrate that, even for degenerate transition channels, the optical intensity can differ because the corresponding matrix elements depend on the spinor structure of the initial and final states.

Note that the first peak originates from two degenerate interbranch transitions, whereas each of the remaining peaks generally arises from four degenerate transitions. This difference can be understood from the angular momentum quantum number $m$: the states with $+m$ and $-m$ are degenerate in both the LB and UB, while the $m=0$ state is nondegenerate. Furthermore, the high degeneracy of the MB allows multiple optically active transitions to occur at the same resonance energy. Consequently, four transitions generally contribute to each peak. However, at $\bar{\Omega}=0.5$, the $(2,0)$ state can couple only to the $(1,\pm 1)$ states, resulting in only two degenerate interbranch transitions. At higher values of $\bar{\Omega}$, four distinct transitions connecting the corresponding states become allowed by the selection rules.

The optical weights for different $\mathrm{LB}\rightarrow\mathrm{MB}$ and $\mathrm{LB}\rightarrow\mathrm{UB}$ transitions are governed by the following analytical expressions:
\begin{eqnarray}\label{Wght_lbmb}
\mathcal{W}_{\pm}^{\mathrm{LB\rightarrow MB}} = \frac{\left(m\pm\xi/2\right)^2} {8\left[(m\pm\xi)^2+1/4\right]}
\end{eqnarray}
and
\begin{eqnarray}\label{Wght_lbub}
\mathcal{W}_{\pm}^{\mathrm{LB\rightarrow UB}}
=
\frac{\left(m\pm\xi/2\right)^2}{16}
\left(
\frac{1}{\lambda_{m\pm\xi}^{d}}
-
\frac{1}{\lambda_m^{d}}
\right)^2,
\end{eqnarray}
where
$\lambda_m^d=\sqrt{m^2+1/4}$.

\begin{figure}
\centering
\includegraphics[width=\linewidth]{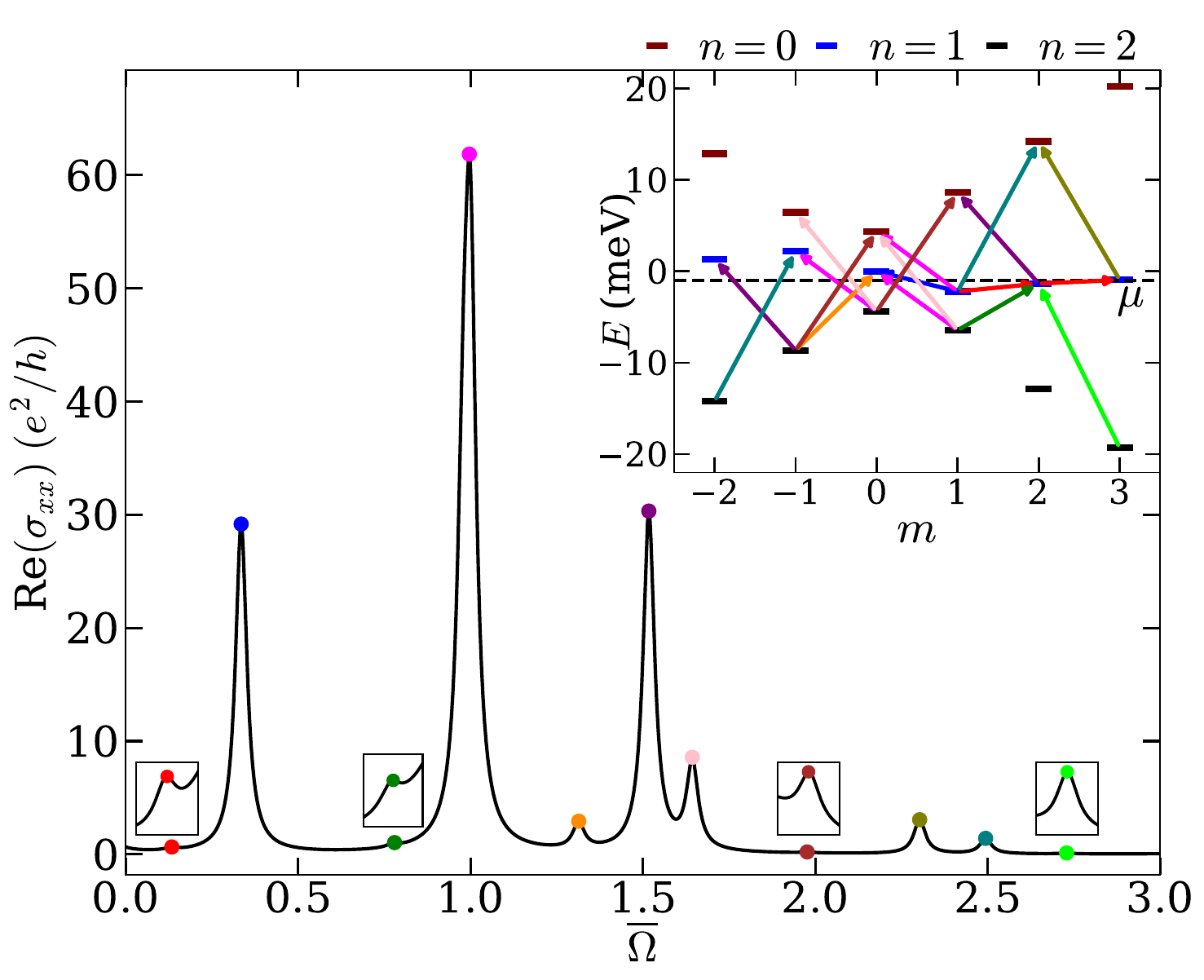}
\caption{ Same as Fig. \ref{fig:sigma_alpha_1.0_chi_0.0}, but in the presence of irradiation with $\chi=0.3$. For the chosen value of the chemical potential, some MB states are occupied in addition to the LB states, as shown in the inset. Consequently, intrabranch transitions between MB states become possible, as indicated by the red arrows, giving rise to the first peak.}
\label{fig:sigma_alpha_1.0_chi_0.3}
\end{figure}

As discussed earlier, irradiation lifts the degeneracy of the MB. Furthermore, for moderate values of $\chi$, the $m\to -m$ degeneracy of the energy levels in the LB and UB is also lifted. Consequently, a richer spectrum of optical resonances emerges in the longitudinal conductivity, as shown in Fig.~\ref{fig:sigma_alpha_1.0_chi_0.3}. For the chosen value of $\mu=-1$ meV, a few MB levels are occupied in addition to the LB states. Consequently, several types of optical transitions are possible, including intrabranch transitions within the MB and interbranch transitions like LB$\to$MB, MB$\to$UB, and LB$\to$UB.

The lowest energy resonance peak originates from two intrabranch transitions, $(1,1)\to(1,2)$ and $(1,2)\to(1,3)$, with corresponding optical weights $\mathcal{W}_+\simeq 0.0138$ and $\mathcal{W}_+\simeq 0.0035$, respectively. When the energy separation between optical transitions becomes comparable to the spectral broadening, their contributions merge into a single conductivity peak. Although these transitions may obey the same angular-momentum selection rule, their spectral weights can differ due to variations in the corresponding optical matrix elements. The second peak also arises from an intrabranch transition, $(1,1)\to(1,0)$, with weight $\mathcal{W}_-\simeq 0.0971$. The third peak corresponds to the interbranch transition $(2,1)\to(1,2)$, with weight $\mathcal{W}_+=0.121$. The fourth peak results from three interbranch transitions: $(2,0)\to(1,-1)$ and $(1,1)\to(0,0)$, both with weight $\mathcal{W}_-=0.2450$, and $(2,1)\to(1,0)$, with weight $\mathcal{W}_-=0.2370$. Within the energy window considered here, a single interbranch transition, $(2,-1)\to(1,0)$, contributes to the fifth peak with optical weight $\mathcal{W}_+=0.003$. While the sixth peak arises from two interbranch transitions, $(2,-1)\to(1,-2)$ and $(1,2)\to(0,1)$, which have equal optical weights of $\mathcal{W}_-=0.230$. The remaining peaks originate from the interbranch transitions indicated in the inset. The optical weights for both intrabranch and interbranch transitions are consistent with the analytical expression
\begin{eqnarray}\label{Weight_al1}
\mathcal{W}_{\pm} = \frac{\gamma^2 (m\pm\xi/2)^2 (\varepsilon_i+\varepsilon_f)^2}{4N_iN_f (\varepsilon_i \mp\beta_\xi/2)^2
(\varepsilon_f\pm \beta_\xi/2)^2},
\end{eqnarray}
which reduces to Eqs. \eqref{Wght_lbmb} and \eqref{Wght_lbub} in the limit $\beta_\xi\to 0$.

\subsection{$0<\alpha<1$}
For $\alpha=0$ and $\alpha=1$, we have presented the results only for the $K$ valley. The longitudinal conductivity in the $K^\prime$ valley exhibits peaks at the same values of 
$\bar{\Omega}$ as those in the $K$ valley. This is because, for a given $\bar{\Omega}$, the energy spectrum in the $K^\prime$ valley supports transitions with the same energy differences as the corresponding transitions in the $K$ valley. This correspondence can be understood by comparing the energy spectra of the two valleys. For example, in the graphene limit, the first conductivity peak originates from the transitions $(2,1)\to(0,0)$ and $(2,0)\to(0,1)$ in the $K$ valley. The corresponding transitions in the $K^\prime$ valley are $(2,-1)\to(0,0)$ and $(2,0)\to(0,-1)$, which give rise to a peak at the same value of 
$\bar{\Omega}$. The same argument applies to $\alpha=1$, since the irradiation does not lift the valley degeneracy of the energy spectrum. Consequently, the peak positions in the longitudinal conductivity remain identical in the two valleys. This correspondence also holds for $0<\alpha<1$ in the absence of irradiation. However, the introduction of radiation significantly alters the scenario in this regime, leading to distinct valley-resolved energy spectra. Consequently, the longitudinal conductivity receives contributions from both intrabranch and interbranch transitions. The corresponding optical weights are given by the following
general expressions
\begin{align}
\mathcal W_+ = \frac{\gamma^2\left(m+\frac{\xi}{2}\right)^2 \left( \varepsilon_i\cos^2\phi + \varepsilon_f\sin^2\phi \right)^2}{N_iN_f \left(\varepsilon_f+\beta_\xi\cos^2\phi\right)^2 \left(\varepsilon_i-\beta_\xi\sin^2\phi\right)^2},
\\
\mathcal W_- = \frac{\gamma^2 \left(m-\frac{\xi}{2}\right)^2\left(
\varepsilon_f\cos^2\phi + \varepsilon_i\sin^2\phi \right)^2}{N_iN_f
\left(\varepsilon_i+\beta_\xi\cos^2\phi\right)^2 \left(\varepsilon_f-\beta_\xi\sin^2\phi\right)^2},
\end{align}
here $i$ and $f$ refer to the initial and final states, respectively.

\section{Summary}
\label{sec:conc}
We have studied the influence of off-resonant high frequency circularly polarized radiation on the electronic properties of a narrow $\alpha$-$T_3$ quantum ring. The resulting quasienergy spectrum reveals that irradiation induces a valley-dependent mass term, renormalizes the Fermi velocity, and lifts some of the zero-field degeneracies. However, the $(m, \xi-m)$ degeneracy for $\alpha=0$ and the valley degeneracy of the levels for $\alpha=1$ remain preserved. The optical response of the driven system to a relatively weak linear polarized probe field has also been investigated within the Kubo formalism. The nature of the response depends strongly on the $\alpha$. For $\alpha=0$, irradiation shifts the interbranch resonance peaks and induces an asymmetry in the channel resolved optical weights at a given valley, reflecting the valley-dependent coupling between the radiation field and the electronic states governed by angular-momentum selection rules.
In the $\alpha=1$ limit, irradiation lifts the degeneracy of the initially flat MB and breaks the degeneracy between states with opposite angular momenta in the upper and lower branches. This irradiation-induced restructuring of the quasienergy spectrum gives rise to a richer optical response, opening additional absorption channels involving both intrabranch and interbranch transitions. Irradiation also induces a valley-contrasting optical response for intermediate values of the interpolation parameter, $0<\alpha<1$.

\end{document}